# PSO-Assisted Design of an Ultracompact and Nonvolatile Switch Using On-Chip Metasurfaces

**Sanaz Zarei**
Sharif University of Technology, Tehran, Iran
szarei@sharif.edu

***Abstract*—Reconfigurable light control in photonic integrated circuits is remarkably important for many emerging applications. Phase-change materials have been recognized as promising candidates to demonstrate photonic reconfigurability. Here, an on-chip metasurface-based phase-change switch with an ultracompact footprint of 6µm×6µm is inverse designed using particle swarm optimization (PSO) algorithm. The designed switch shows an insertion loss of less than 0.82dB and an extinction ratio between the outputs of more than 11.5dB at 1550nm, in both amorphous and crystalline states of the phase-change material $Sb_2Se_3$.**

## 1. Introduction

Integration of phase-change materials (PCMs) with silicon photonic structures paves the way for programmable photonic integrated circuit (PIC) devices [1-3], particularly on-chip optical switches [4-7], due to their large refractive index contrast between amorphous and crystalline states, which is much more significant than the refractive index contrast induced by thermo-optic or electro-optic effects.

On-chip one-dimensional (1D) metasurfaces provide exceptional flexibility in controlling the light propagation through a spatially-dependent abrupt phase-change interface appointed by artificial arrays of engineered subwavelength nanostructures [7-10]. They have realized plenty of ultracompact and efficient on-chip photonic devices such as beam splitters [11], convolvers [12], integrators [13], and optical neural networks [10, 14]. Here, an on-chip phase-change switch based on on-chip 1D metasurfaces is inverse-designed using particle swarm optimization (PSO) algorithm.

## 2. Materials and Methods

### *A. Structure Design*

The geometry of the proposed on-chip 1×2 switch is shown in Fig. 1(a), using dark gray color for silicon and dark blue for $Sb_2Se_3$. The device is designed on standard silicon-on-insulator (SOI) platform with 220nm top silicon, 2µm buried oxide, and 2µm-thick oxide topcoat. The 1×2 switch consists of an input waveguide, two output waveguides, and a 6µm×6µm switching region. The cross-section of the input, output1 and output2 waveguides are all chosen to be 1µm (width) × 220nm (height). The center-to-center distance between the output waveguides is set to be 3.5µm to avoid crosstalk between adjacent waveguides (the centers of output1 and output2 are located at y = 1.2µm and y = -2.3µm, respectively). The switching region is composed of two materials of silicon and $Sb_2Se_3$ with equal occupying areas. As can be observed in Fig. 1, the presented structure shows the dominant output1 transmission, when $Sb_2Se_3$ is in amorphous state (a-$Sb_2Se_3$), and dominant output2 transmission, when $Sb_2Se_3$ is in crystalline state (c-$Sb_2Se_3$). A 2.5D finite difference time domain (varFDTD) method via the Lumerical Mode Solutions commercial software package is used to perform electromagnetic simulations with perfectly matched layer (PML) boundary conditions to reduce the reflections in the simulation domain, the results of which are verified using Lumerical FDTD software. The $TE_0$ mode is launched into the input waveguide with the wavelength of 1550nm. Within the simulations, the refractive indices of a-$Sb_2Se_3$ and c-$Sb_2Se_3$ are set to $n_a = 3.285 + 0.00001j$ and $n_c = 4.05 + 0.00001j$, respectively.

### *B. On-chip Metasurfaces*

The switching performance of the presented scheme can be optimized by exploiting the on-chip 1D metasurfaces (metalines) with subwavelength features. The goal is, therefore, to inverse design an ultracompact on-chip switch with minimized insertion loss and maximized extinction ratio between output ports. For on-chip metalines, 1D arrays of etched rectangular slots filled with $SiO_2$ are considered. These $SiO_2$-filled slots can be created within either silicon or $Sb_2Se_3$. Each on-chip metaline includes 20 equally-spaced slots (along the y-direction) with a center-to-center distance (lattice constant) of 300nm, half of which are located inside the silicon region and the remaining half are placed within the $Sb_2Se_3$ region (Fig. 2(a)). The length, width and height of the slots in the metalines are design parameters. To streamline the optimization process, the width and height of all slots within the metalines are fixed to 75nm and 220nm, respectively. The height of the slots is chosen equal to the thickness of the top silicon membrane, and the width of the slots is selected to satisfy the near-unity transmission amplitude and large variation of transmission phase contrast between a-$Sb_2Se_3$ and c-$Sb_2Se_3$ for the guided TE-polarized wave through each slot by changing the slot length (Fig. 2(f)). The slot width selection is performed based on transmission amplitude and phase maps in Fig. 2 at both a-$Sb_2Se_3$ and c-$Sb_2Se_3$ states. The transmission phase and amplitude of a $SiO_2$-filled slot within silicon, by fixing the slot width at 75nm, is also derived based on previous works in [8, 14] (Fig. 2(f)). To produce the results presented in Fig. 2, the three-dimensional (3D) FDTD simulations are conducted using Lumerical FDTD. For transmission measurements, FDTD ports with a fixed distance of 6μm along the x-direction, x-axis as the injection axis, and 1550nm as the excitation wavelength, are exploited.

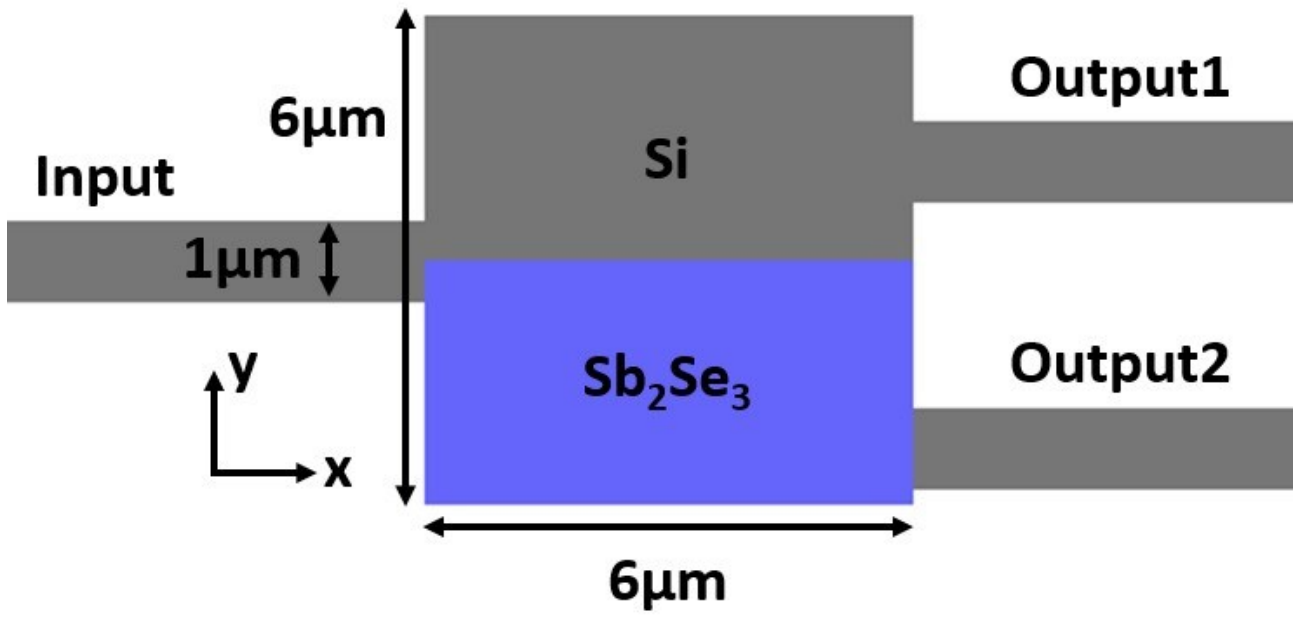

(a)

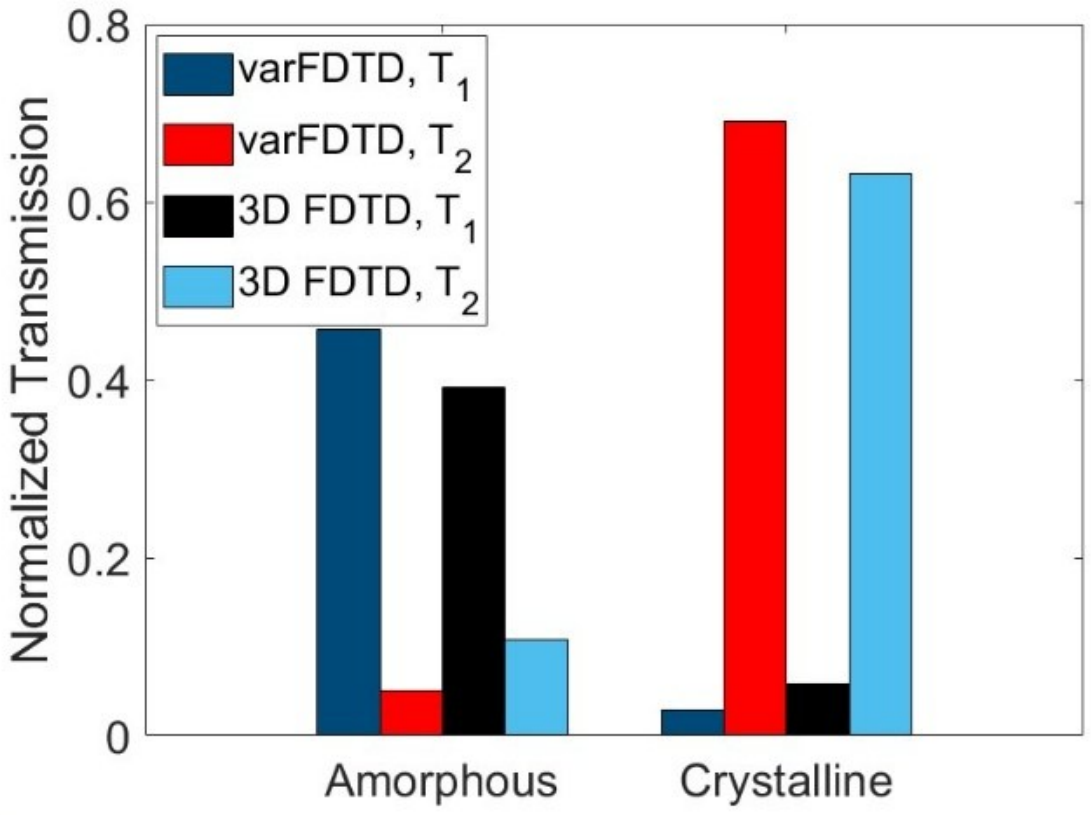

(b)

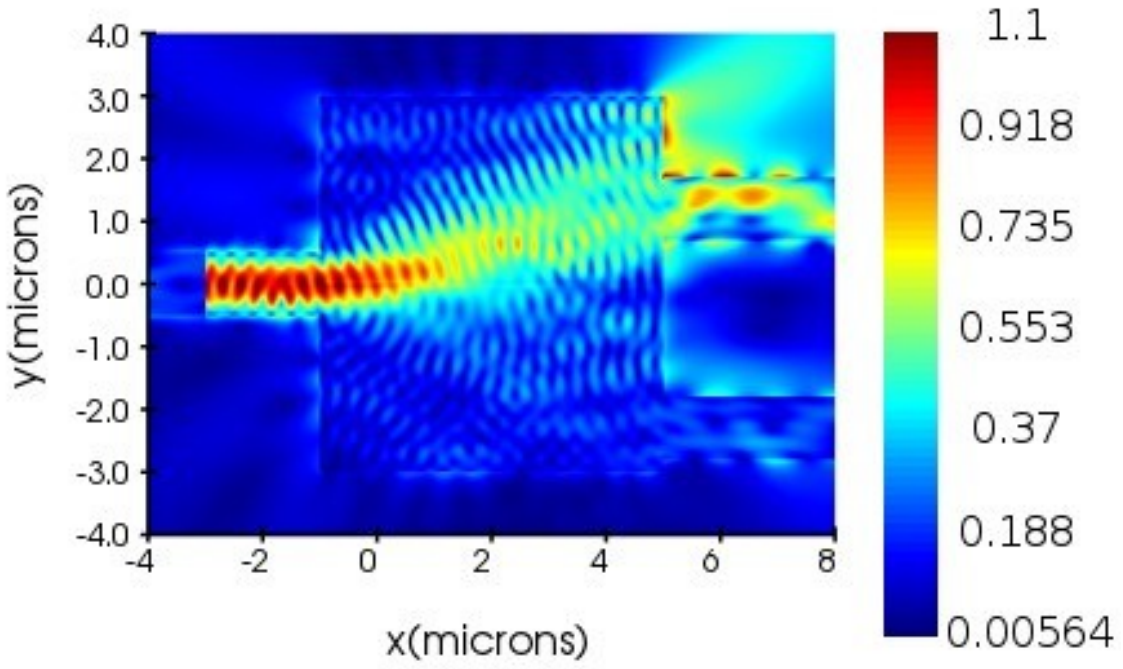

(c)

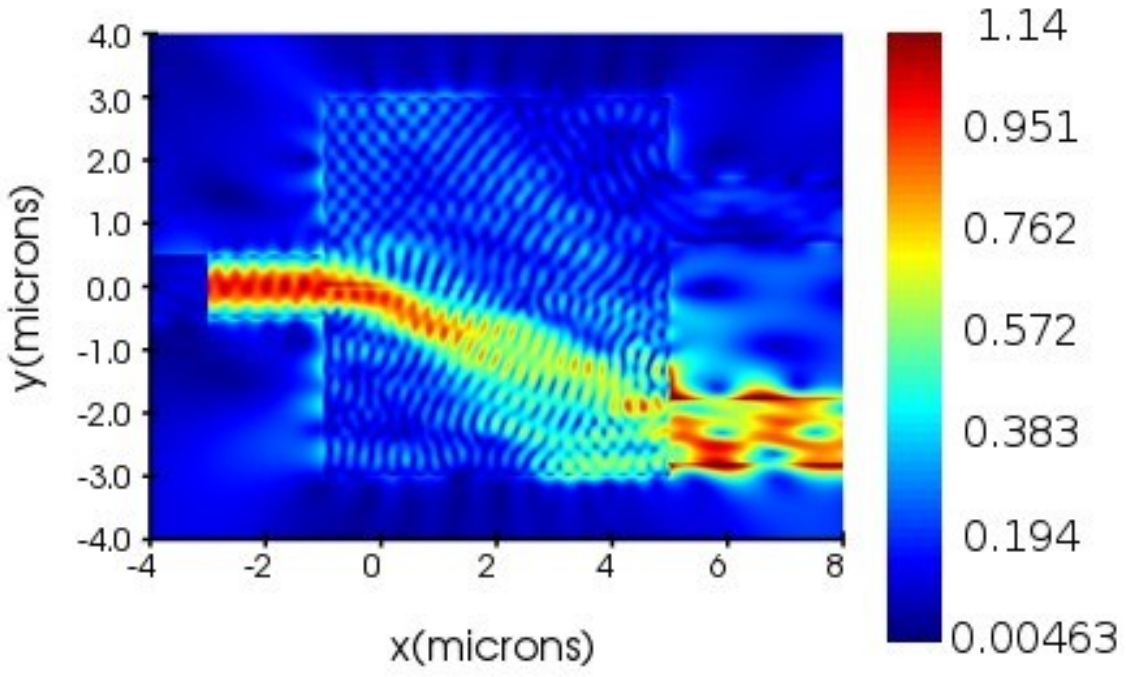

(d)

Fig. 1. (a) 2D schematic of the unoptimized on-chip switch, (b) The normalized output transmissions (with input transmission) at both amorphous and crystalline states in the presented scheme, calculated by 2.5D variational FDTD solver (varFDTD) of Lumerical Mode Solution and verified by Lumerical 3D FDTD. The x-y view of the electric field distribution in the presented structure, at the middle plane of the silicon device layer (c) in amorphous state, (d) in crystalline state.

### *C. Particle Swarm Optimization Algorithm*

There are several evolutionary algorithms such as genetic algorithm, differential evolution, and particle swarm optimization [15]. PSO is a stochastic population based optimization technique inspired by swarm intelligence in nature. It is easy to implement, doesn’t require gradient information, and has fast convergence. It can solve complex optimization problems with large search space for which other evolutionary algorithms are ineffective. Starting from the initial position, each particle moves through the search space to find the best position [15]. The algorithm proceeds to find the best position with a minimum figure of merit (FOM). The positions and velocities of the particles are updated in each iteration according to the following relations [15]:

$$\begin{aligned} \upsilon_t = \omega\upsilon_{t-1} &+ c_1\eta_1(p_{best,t-1} - x_{t-1}) \\ &+ c_2\eta_2(g_{best,t-1} - x_{t-1}) \end{aligned} \tag{1}$$

$$x_t = \upsilon_t + x_{t-1} \tag{2}$$

where $x_t$ and $\upsilon_t$ are the position and velocity of the particles at iteration $t$. $p_{best,t-1}$ and $g_{best,t-1}$ are referred as the particles’ best positions and global best position at iteration $t-1$. $\omega$ is the inertial weight, $c_1$ and $c_2$ are the cognitive and social coefficients, respectively, and $\eta_1$ and $\eta_2$ are random coefficients between 0 and 1. In this work, $c_1$ and $c_2$ are specified to be 1.5 and $\omega$ is fixed to 0.7. The population size and the number of iterations are set to be 20 and 200, respectively. To minimize the insertion loss and maximize the extinction ratio over the operational bandwidth, the FOM is defined as below:

$$
\begin{aligned}
&FOM = FOM_{amorphous} + FOM_{crystalline} \\
&FOM_{amorphous} = \frac{1}{M}\sum_{1}^{M}\left(\left|1-T_1\right|+\left|T_2\right|\right) \\
&FOM_{crystalline} = \frac{1}{M}\sum_{1}^{M}\left(\left|T_1\right|+\left|1-T_2\right|\right)
\end{aligned}
\tag{3}
$$

where $T_1$ and $T_2$ are the transmissions to output1 and output2, respectively, and M denotes the number of wavelengths within the operation bandwidth. This FOM targets at maximizing $T_1$ and minimizing $T_2$ in the amorphous state, while minimizing $T_1$ and maximizing $T_2$ in the crystalline state, over the whole operation bandwidth. The algorithm evaluates the FOM for all particles in each iteration and optimizes the lengths of $SiO_2$-filled slots. Each slot has a varying length between 0 and 900nm which is to be optimized by PSO. There is a total of five metalines with 1µm separation within the switching region. Each metaline includes 20 meta-atoms (slots).

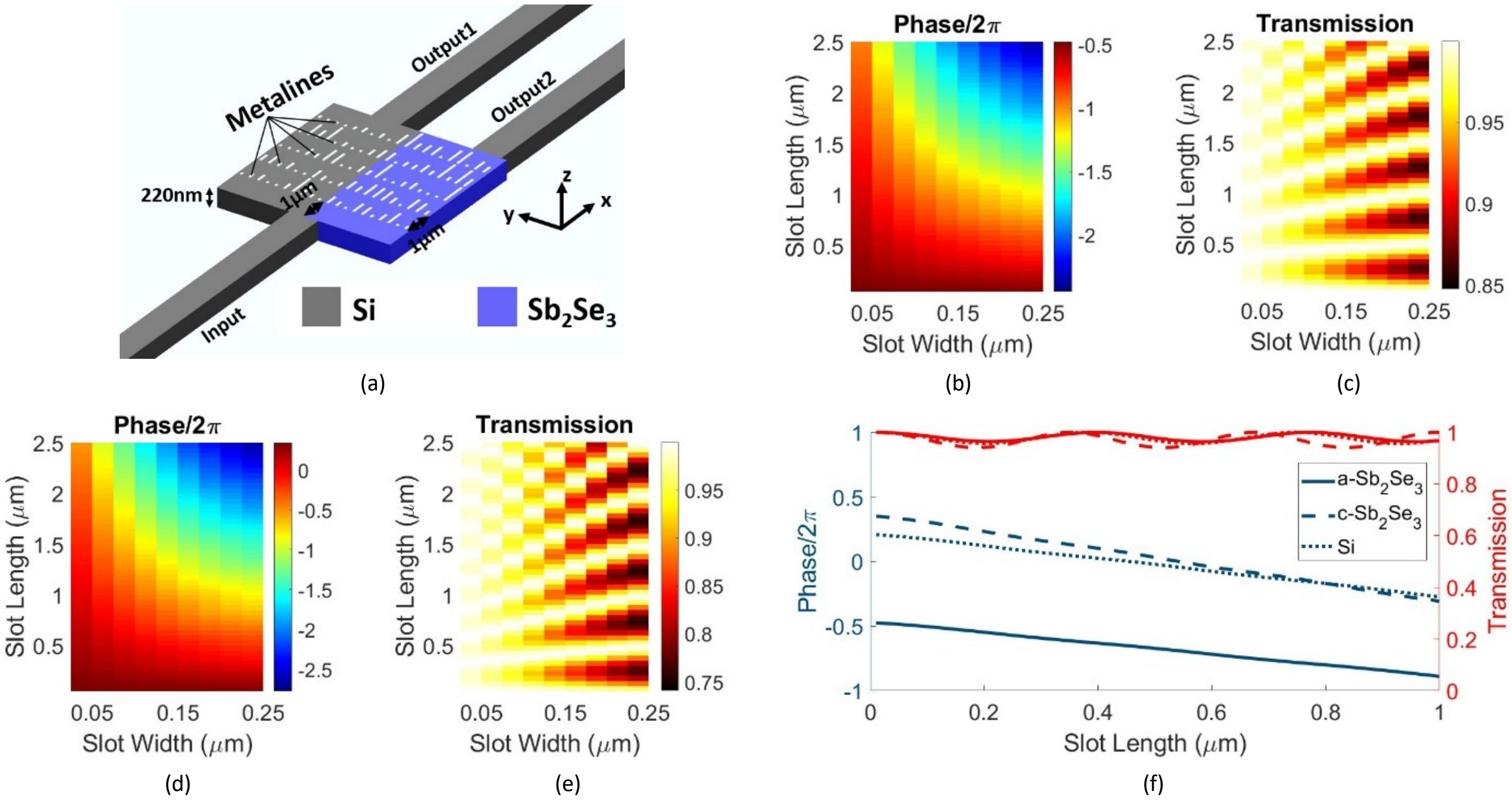

Fig. 2. A 3D scheme of the unoptimized 1×2 phase-change switch based on on-chip metalines. There are five metalines, each having 20 $SiO_2$-filled slots. Transmission phase (b) and amplitude (c) of each slot within a-$Sb_2Se_3$ background for TE-polarized guided wave, versus slot length and width. Transmission phase (d) and amplitude (e) of each slot within c-$Sb_2Se_3$ background for TE-polarized guided wave, versus slot length and width. (f) The transmission phase and amplitude of a slot within a-$Sb_2Se_3$, c-$Sb_2Se_3$ and silicon, when the slot width is fixed at 75nm. The operation wavelength is 1550nm.

## 3. Results

Figure 3 illustrates the optimization results. To benefit from faster runtime and lower memory requirements, Lumerical 2.5D FDTD (varFDTD) is used for structural modeling in the optimization. The final optimization results, however, are re-simulated and represented with 3D FDTD in figures 3(g) and 3(h). 3D FDTD has more accurate results but each simulation takes a very long time to run. Optical C-band (1530 to 1565nm) is considered as the desired operation bandwidth within the optimization. Figure 3(a) shows the FOM change with iteration during optimization. The FOM keeps decreasing from the initial value of 1.0496 to 0.4581 in the last iteration. The optimized outputs’ transmissions, the optimized structure, the electric field distributions within the optimized structure, and the outputs’ transmission spectrums, at both amorphous and crystalline states are all depicted in Fig. 3. It should be mentioned that all the transmissions displayed in Fig. 3 are normalized to the input transmission $T_{in}$. The insertion loss (IL) of the optimized switch at 1550nm, calculated from equation (4), is 0.82dB and 0.68dB at amorphous and crystalline states, respectively.

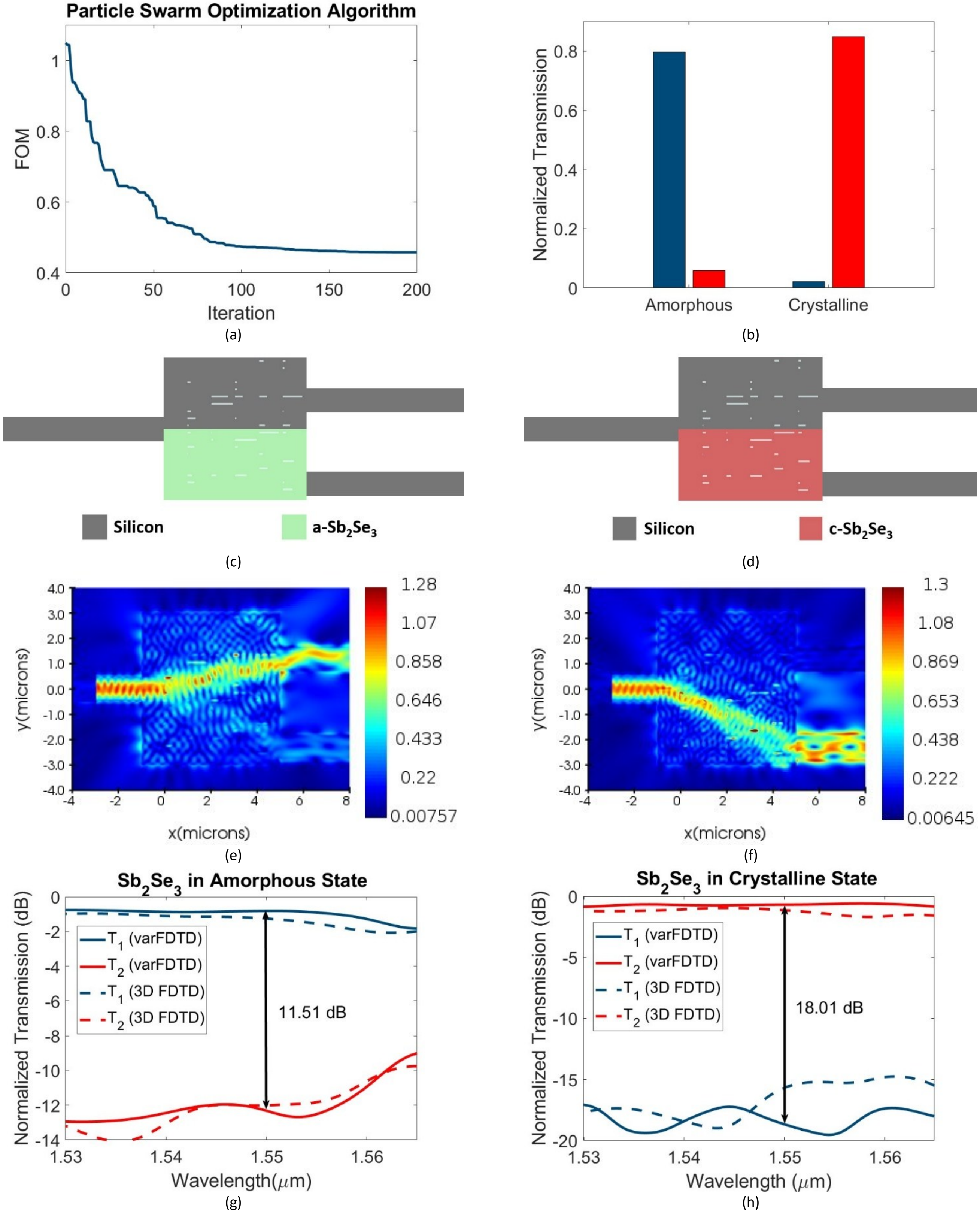

Fig. 3. (a) The FOM change versus iteration during PSO optimization, (b) The normalized optimum output transmissions at both amorphous and crystalline states. (c) and (d) The optimized meta-switch at amorphous and crystalline states, respectively. (e) and (f) The x-y view of the electric field distribution within the optimized structure at amorphous and crystalline states, respectively. (g) Transmission spectrum of the optimized switch at amorphous state, (h) Transmission spectrum of the optimized switch at crystalline state. The transmission spectrums presented in (g) and (h) are computed using both varFDTD and 3D FDTD.

At 1550nm, the extinction ratio (ER) between the outputs, computed by equation (5), is approximately 11.51dB at amorphous state and 18.01dB at crystalline state.

$$IL = -10\log(T_{1(2)} / T_{in}) \tag{4}$$

$$ER = 10\log(T_{1(2)} / T_{2(1)}) \tag{5}$$

As was indicated before, the lengths of slots within the metasurfaces are constrained to be within the range of (0,900nm) during the optimization. In figures 3(c) and 3(d), it can be observed that many of the slots within the metasurfaces adopted zero lengths in the optimization. A few other ones has very small slot lengths, which may be challenging to fabricate. Elimination of these slots with very small lengths has minute effects on the performance. It is also possible to change the lengths of such slots to the minimum easily-fabricable slot-length, providing that such variations lead to a better FOM comparing to when the slot is eliminated.

The presented switch can find applications in programmable and reconfigurable photonic circuits which do not require fast switching and extreme endurance [16-17]. It can be switched either optically or electrically by using external thermal heaters [18]. Transparent conductors such as Indium Tin Oxide (ITO) and graphene can be used as external heaters to reduce insertion loss and enable large area switching [18]. The surrounding materials thermal design can also increase the switching speed and decrease the switching energy [17].

## 4. Conclusions

In conclusion, an on-chip 1×2 phase-change switch, based on a hybrid Si/$Sb_2Se_3$ platform integrated with on-chip 1D metasurfaces, with a footprint of only 6µm×6µm is proposed. The switching of the $Sb_2Se_3$ region between amorphous and crystalline states, enables the switching of the output light between two output channels. With the assistance of multi-layered on-chip metasurfaces, the performance of presented ultracompact and nonvolatile switch is optimized using particle swarm optimization algorithm within the target wavelength range of 1530nm to 1565nm. Further optimization of the switch performance can be accomplished using a more accurate simulation tool like Lumerical FDTD with much longer simulation times and expenses.

## Statements & Declarations

## Funding

The author declares that no funds, grants, or other support were received during the preparation of this manuscript.

## Competing Interests

The author has no relevant financial or non-financial interests to disclose.

## Author Contributions

S. Z. performed the study conception and design, accomplished the FDTD simulations, carried out the PSO optimization, analyzed the results, and wrote the manuscript.

## Data Availability

No datasets were generated or analyzed during this study.

## Ethics declarations

This article does not contain any studies involving animals or human participants.